\documentclass[11pt,a4paper]{article}

\usepackage[T1]{fontenc}
\usepackage[utf8]{inputenc}
\usepackage{lmodern}
\usepackage[margin=2.5cm]{geometry}
\usepackage{amsmath}
\usepackage{graphicx}
\usepackage{booktabs}
\usepackage{authblk}
\usepackage{microtype}
\usepackage[font=small,labelfont=bf]{caption}
\usepackage[round]{natbib}
\usepackage[colorlinks=true,allcolors=blue]{hyperref}

\newcommand{\species}[1]{\textit{#1}}
\newcommand{\opt}[1]{\texttt{-{}-#1}}

\newcommand{\sref}{S_{\mathrm{ref}}}

\title{pyVARUS: fast sampling of RNA-Seq reads from the Sequence Read Archive
       for genome annotation}
\author{Lars Gabriel}
\author{Katharina J.~Hoff\thanks{Corresponding author:
  \href{mailto:katharina.hoff@uni-greifswald.de}{katharina.hoff@uni-greifswald.de}}}
\affil{Institute of Microbiology, University of Greifswald,
       Greifswald, Germany}
\date{December 2026}

\begin{document}
\maketitle

\begin{abstract}
\noindent
The Sequence Read Archive can contain far more RNA-Seq data of a species than is required for annotating its
genome. VARUS addresses this problem by iteratively sampling small batches of reads from those
sequencing runs that are expected to contribute most to the coverage of the genome. However, it processes
batches strictly one after the other. Here, we describe pyVARUS, a reimplementation of VARUS in Python that
overlaps download, alignment, and counting of batches in time, and that also samples long reads. In two algal
genomes and in \species{Drosophila melanogaster}, sampling 1,000 batches of 50,000 spots took on average between
16 and 25\,min, which is 11 to 17 times faster than a serial execution of our Python
implementation. In mouse, with 2 million
available sequencing runs, sampling took between 15 and 20\,min. The coverage score that is maximized during sampling
reached 99.5 to 100.4\,\% of the score of this serial execution in the algae, and 77 to 89\,\% in
\species{D.~melanogaster}. In \species{D.~melanogaster}, however, the runs from which most batches were sampled
were mostly ChIP-Seq and similar libraries that are labeled as transcriptomic in the SRA. pyVARUS is freely available at \url{https://github.com/Gaius-Augustus/pyVARUS}.
\end{abstract}

\section{Introduction}

The annotation of protein-coding genes in eukaryotic genomes benefits from transcriptome data because spliced
alignments of RNA-Seq reads provide evidence about the location of introns. Fully automated annotation
pipelines such as BRAKER3 \citep{braker3_2024} therefore accept RNA-Seq data as input. For many species,
suitable data has already been deposited in the Sequence Read Archive \citep[SRA;][]{sra_2022}. However, the
amount of available data can by far exceed what is required for annotating a genome. At the time of our
experiments (September 2026), the SRA listed 115,457 runs of \species{Drosophila melanogaster} whose library
source is RNA, and 2.0 million such runs of mouse. It is not practical to download and align all of them. When
selecting a subset, it has to be considered that the reads of some runs cover only a few highly expressed
genes, and that the metadata of other runs is incorrect with respect to the organism or the type of library.

VARUS \citep{varus_2019} automates the selection of reads. It downloads a small batch of reads from one
sequencing run, aligns this batch to the genome, and uses the alignments of all batches that were obtained so
far to estimate which run will contribute most to the coverage of the genome. The next batch is drawn from
that run. With the complete set
of sampled reads, VARUS achieved both a higher sensitivity and a higher specificity on intron level than a manual
selection of runs in six out of twelve species, while fewer reads were downloaded \citep[Table~2]{varus_2019}.

VARUS was implemented in C++ and Perl. It processes batches strictly one after the other, i.e., the next run
is selected after the previous batch has been downloaded, aligned, and counted. We initially ported this
serial loop to Python without changing the algorithm. In five species, the port required between 4.3 and
29.7\,h for sampling 1,000 batches (with 16 or 48 threads). In \species{D.~melanogaster}, 2.9 of 4.3\,h were spent on downloading
reads. In addition, the original VARUS is restricted to short reads.

Therefore, we here describe pyVARUS, which overlaps the steps of the sampling loop in time and which is also
able to sample long reads. In this manuscript, we first describe the sampling algorithm and the modifications
that we made in order to accelerate it. Subsequently, we report the runtime of pyVARUS in genomes of different
size and with different numbers of available runs, and the effect of our modifications on the sampled reads.
Further, we report on features that we tested but did not adopt.

\section{Methods}

\subsection{Sampling algorithm}

pyVARUS uses the algorithm described in \citet{varus_2019}, which we briefly summarize here. In the following, a \emph{run} is a
sequencing run in the SRA. The list of candidate runs is retrieved with the Entrez query
\texttt{"\textit{species}"[orgn] AND biomol\_rna[Prop]}, i.e., runs are selected by the type of molecule that is stated in their
metadata, and not by the library strategy. The genome is divided into $T$ tiles of 5\,kb. Let $c_j$ be the number of uniquely mapped reads or read pairs
(UMRs) on tile $j$, summed over all batches that have been sampled so far. The objective is to maximize the score
\begin{equation}
  S(c) = \sum_{j=1}^{T} \ln(1 + c_j),
  \label{eq:score}
\end{equation}
which favors additional reads on tiles that are covered by few reads. For each run $r$, the distribution of its reads
across tiles is estimated as
\begin{equation}
  \hat{p}^{\,r}_j \;\propto\; c^{\,r}_j + \lambda\, T\, \bar{p}_j + a ,
  \label{eq:phat}
\end{equation}
where $c^{\,r}_j$ is the number of UMRs of run $r$ on tile $j$, and $\bar{p}_j$ is the fraction of all UMRs that map to tile $j$. The
parameter $\lambda$ is the weight of this pooled profile, and $a$ is a pseudocount. A batch consists of $b=50{,}000$ spots. The
expected number of useful reads $e_r$ in a batch is $b$ multiplied with the sum of the uniquely mapped fraction and the spliced
fraction of reads in the previous batches of the run. The next batch is drawn from the run with the largest expected gain $S(c +
e_r\,\hat{p}^{\,r}) - S(c)$. Ties are broken at random, with a preference for longer reads. A batch is rejected if less than 5\,\% of its reads
map uniquely (quality gate), and the run is then excluded from further sampling. By default, sampling terminates after 1,000 batches.

VARUS uses $\lambda=10$ and $a=1$, whereas the default values in pyVARUS are $\lambda=3$ and $a=0.1$. We
explain this choice in Section~\ref{sec:smoothing}.

\begin{figure}[t]
  \centering
  \includegraphics[width=\textwidth]{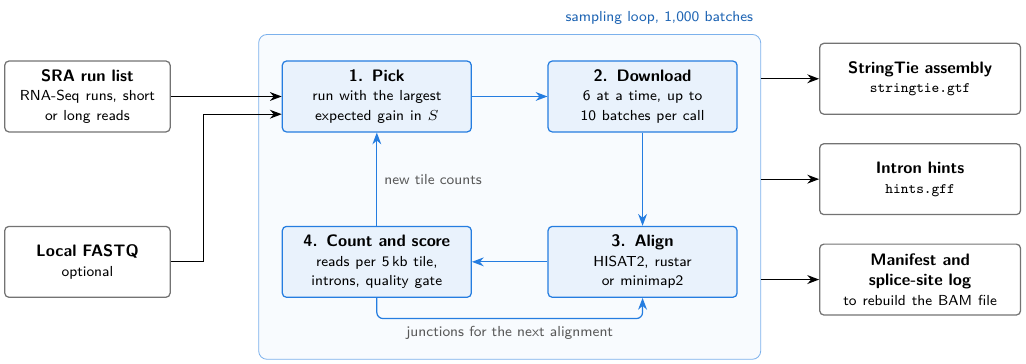}
  \caption{Illustration of the pyVARUS workflow. Steps 1 to 4 overlap in time: while one batch is being
    counted, the next batch is aligned, and further batches are downloaded.}
  \label{fig:workflow}
\end{figure}

\subsection{Concurrent sampling loop}

In the serial loop, the most time-consuming step is the download of reads with \texttt{fastq-dump} (2.9 of
4.3\,h in \species{D.~melanogaster}). Obtaining a single batch from three different runs took 6, 8, and 27\,s,
respectively (Table~\ref{tab:batchsize}). We therefore modified the loop such that downloads overlap with each
other and with all other steps (Figure~\ref{fig:workflow}).

Firstly, pyVARUS keeps six downloads in progress at any time. When the next run is selected, the expected read
counts of batches that are still being downloaded are added to the observed counts, because otherwise all
parallel downloads might be assigned to the same run. These additional counts can only decrease the expected
gain of a run (Equation~\ref{eq:score}). We therefore select the run with the lazy greedy algorithm by
\citet{minoux_1978}: the gains without the downloads in progress serve as upper bounds, runs are evaluated in
the order of these bounds, and the search stops as soon as the recomputed gain of a run is at least the upper
bound of the next run. This yields the same run as recomputing the gains of all runs. Within one selection,
$\hat{p}^{\,r}$ and $e_r$ are fixed; after each batch has been counted, they are estimated again and the gains
of all runs are recomputed. Secondly, if the algorithm selects the same run repeatedly, up to ten
consecutive batches of this run are merged into a single download. To this end, the selection is repeated with
the expected counts of the batches that are already part of the download. Batches are only merged after the
first batch of a run has passed the quality gate. A merged download is thus decided on before its reads have
been counted.

Thirdly, the next batch is aligned in the background while the current batch is being counted (align-ahead).
Merged batches are split by genomic region and counted by several processes (parallel scan), which yields
results that are identical to counting in a single process. The number of threads specified by the user is
distributed among the steps that are executed simultaneously.

In addition, we reduced the overhead of bookkeeping. The estimator in Equation~\ref{eq:phat} was implemented
with sparse counts, the splice site file for the aligner is only rewritten if new splice junctions were
discovered, and alignments of individual batches are merged in the background. Runs that have not been
sampled, yet, are indistinguishable for the algorithm and are therefore treated as a single pool. This makes
it feasible to process lists with millions of runs. If pyVARUS is restricted to one download at a time and
executed with $\lambda=10$ and $a=1$, it selects the same sequence of runs as the serial version.

\subsection{Alignment of short and long reads}

By default, short reads are aligned with HISAT2 \citep{hisat2_2019}. While the original VARUS was designed for
short reads, pyVARUS can also be applied to long reads (option \opt{longreads}). In this case, the list of
candidate runs is restricted to PacBio and Oxford Nanopore runs of the target species, from which batches are
sampled with the algorithm described above. Conversely, runs of these two platforms are excluded when short
reads are sampled. Since long-read runs comprise far fewer reads than short-read
runs, the default batch size is reduced to 2,000 reads. Long reads are aligned with minimap2
\citep{minimap2_2018}, using settings that are selected automatically according to the sequencing platform of
each run. Short and long reads cannot be combined in a single execution of pyVARUS. However, the resulting
alignments of a short-read and a long-read execution can subsequently be assembled together with the command
\texttt{varus assemble}.

Some organisms are known to have very short introns. For example, introns of the ciliate \species{Stentor
coeruleus} have a length of 15 or 16\,bp. HISAT2 is not able to align introns shorter than 20\,bp. For such
species, we provide the option to align short reads with rustar-aligner \citep{rustar_2026}, a
reimplementation of STAR \citep{star_2013} in Rust (option \opt{aligner rustar}). The minimal intron length is
specified with \opt{min-intron-len} (e.g., 15 for \species{S.~coeruleus}) and is applied both during alignment
and during the generation of intron hints. We recommend to set this value to the length of the shortest
expected intron, and not lower, because any gap of at least this length is aligned as an intron. Values of 20
and larger are also compatible with HISAT2. The maximal intron length can be limited with
\opt{max-intron-len}.

\subsection{Input and output}

pyVARUS samples reads from the SRA, from local FASTQ files in gzip format, or from a combination of both.
After sampling, alignments are merged with SAMtools \citep{samtools_2021} and assembled into transcripts with
StringTie \citep{stringtie_2026}, which is executed in long-read mode if long reads were sampled. Further,
intron hints are written in the format that is used by AUGUSTUS \citep{augustus_hints_2008}. The BAM file is
subsequently deleted unless the user requests to keep it.

In order to allow for reproducing the alignments without archiving large files, pyVARUS generates a manifest.
It contains the spot range of each batch, the version of the splice site file that was used for aligning the
batch, the versions of all tools, and the MD5 checksum of the genome. On the basis of the manifest, a log of
the splice site file, and the genome, the command \texttt{varus replay} downloads and aligns the same reads
again. The number of aligner threads is also taken from the manifest, because we observed that about 1\,\% of
the alignment records of a batch differ if HISAT2 is executed with 15 instead of 13 threads.

pyVARUS is available as a container. For processing several species, we provide a Nextflow \citep{nextflow_2017} pipeline.

\subsection{Benchmarking}
\label{sec:benchmarks}

Runtime and sampling results were measured in the genomes of four species: \species{Coelastrella tenuitheca}
(GCA\_051903525.1, 80.6\,Mb, 9 runs), \species{Chlorella sorokiniana} (GCA\_025917655.1, 38.8\,Mb, 391 runs),
\species{D.~melanogaster} (GCF\_000001215.4, 144\,Mb, 115,457 runs), and \species{Mus musculus} (GCF\_000001635.27,
2.7\,Gb, 2.0 million runs). In addition, we used two vertebrate genomes for further runtime measurements and
for testing an option of HISAT2: \species{Takifugu rubripes}
(GCF\_901000725.2, 384\,Mb, 762 runs) and \species{Bos taurus}
(GCF\_002263795.3, 2.8\,Gb, 47,394 runs).

As a reference, we executed the serial loop in Python ($\lambda=10$, $a=1$, one download at a time) once per
genome, with the same code base, the same list of runs, and the same compute resources as pyVARUS. We refer to
this as the \emph{serial reference}. For \species{T.~rubripes} and \species{B.~taurus}, we instead compare to
earlier results of our first Python version, which was executed with 16 threads. In these two cases, 14 and 49
of the 1,000 batches were rejected, respectively. We did not generate a serial reference for
\species{M.~musculus}, and we did not benchmark the original implementation in C++.

All experiments were performed with 1,000 batches and, unless stated otherwise, with 48 threads (24 physical
cores) on nodes of an HPC cluster. Data was stored on node-local disks, and all jobs shared the internet
connection of the cluster. Experiments with the final settings were repeated with three random seeds. We
report the wallclock time of sampling, including the final merging of alignments. Retrieving the list of runs,
building the genome index, and the assembly with StringTie are not included. The experiments on runtime and
sampling were performed in September 2026 with development versions of pyVARUS that preceded version 2.3.0. At
that time, long-read runs were not yet excluded from the lists of candidate runs for short reads.

We report the score $S$ relative to the score $\sref$ of the serial reference, and the number of rejected
batches. For \species{D.~melanogaster} and \species{M.~musculus}, we further compare the introns in the
sampled alignments to the introns between coding exons in the RefSeq annotation (for
\species{D.~melanogaster}, this is FlyBase release 6.54). Following \citet{varus_2019},
we define sensitivity (Sn) as the fraction of reference introns that were found in the alignments, and
specificity (Sp) as the fraction of introns in the alignments that are contained in the reference. Both are
given for all introns, or for introns that are supported by at least two or at least five reads, as indicated
in each table. Not every threshold was evaluated in every experiment.

\section{Results}

We first report the runtime of pyVARUS and the contribution of individual modifications. Subsequently, we
describe how the choice of smoothing parameters influences which runs are sampled. Finally, we present results
for species with short introns, and for features that we did not adopt.

\subsection{Runtime}

\begin{figure}[t]
  \centering
  \includegraphics[width=\textwidth]{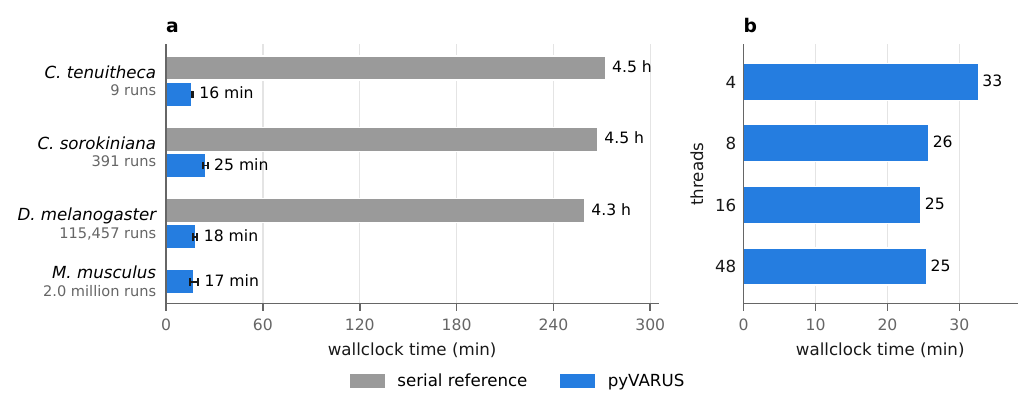}
  \caption{Wallclock time for sampling 1,000 batches. (a)~Four genomes, 48 threads. For pyVARUS, we show
    the mean of three random seeds (whiskers indicate the range). The serial reference was executed once per genome, and not
    for \species{M.~musculus}. (b)~\species{C.~sorokiniana} with 4 to 48 threads (one random seed).}
  \label{fig:runtime}
\end{figure}

With the final settings, sampling 1,000 batches took on average 16\,min in \species{C.~tenuitheca}, 25\,min in
\species{C.~sorokiniana}, and 18\,min in \species{D.~melanogaster} (see Figure~\ref{fig:runtime}a and
Table~\ref{tab:final}). This is 17, 11, and 14 times faster than the serial reference, respectively. In
\species{M.~musculus}, sampling took 17\,min on average (see also Table~\ref{tab:mouse}). Although the list of
available runs is 17 times longer for \species{M.~musculus} than for \species{D.~melanogaster}, this did not
lead to an increased runtime.

For two further vertebrate genomes, we performed a single experiment each. Our first Python version required
15.2\,h for \species{T.~rubripes} and 29.7\,h for \species{B.~taurus} with 16 threads. pyVARUS required 19 and
32\,min, respectively, with 48 threads (for \species{B.~taurus}, this is the runtime of the complete job).

The runtime of pyVARUS is limited by downloads if a sufficient number of threads is available. In
\species{C.~sorokiniana}, sampling took between 25 and 26\,min with 8, 16, and 48 threads. With 4 threads, the runtime increased to 33\,min (see
Figure~\ref{fig:runtime}b). The number of threads had little effect on the sampling result: the score varied
between 99.5 and 99.7\,\% of the serial reference, and the number of introns between 144,000 and 145,000 (see
Table~\ref{tab:threads}).

\begin{table}[t]
  \centering
  \small
  \caption{Results of sampling 1,000 batches with the final settings of pyVARUS, using 48 threads. Ranges are
    given for three random seeds, the serial reference was executed once. $S/\sref$ is the score relative to the serial reference
    (in the case of \species{M.~musculus} relative to seed 1). Sensitivity (Sn) and specificity (Sp) were computed for
    introns that are supported by at least five reads. Values that were not determined are marked with --.}
  \label{tab:final}
  \setlength{\tabcolsep}{4pt}
  \begin{tabular}{@{}llrrrrr@{}}
    \toprule
    & & Wallclock & Rejected & $S/\sref$ & Sn & Sp \\
    Genome & Sampling & time (min) & batches & (\%) & & \\
    \midrule
    \species{C.~tenuitheca} & serial reference & 272 & 0 & 100 & -- & -- \\
     & pyVARUS & 15.8--16.6 & 0 & 100.4 & -- & -- \\
    \addlinespace
    \species{C.~sorokiniana} & serial reference & 268 & 371 & 100 & -- & -- \\
     & pyVARUS & 23.1--25.8 & 402--420 & 99.5--99.8 & -- & -- \\
    \addlinespace
    \species{D.~melanogaster} & serial reference & 260 & 83 & 100 & -- & -- \\
     & pyVARUS & 16.5--19.4 & 26--45 & 77.2--89.3 & 0.879--0.914 & 0.483--0.581 \\
    \addlinespace
    \species{M.~musculus} & pyVARUS & 15.1--19.9 & 6--12 & 89.9--101.6 & 0.731--0.771 & 0.729--0.762 \\
    \bottomrule
  \end{tabular}
\end{table}

The largest reduction in runtime was achieved by downloading batches in parallel. Compared to the serial
reference, sampling was 2.7 to 3.5 times faster with three parallel downloads, and 4.5 to 5.1 times faster
with six parallel downloads (see Tables~\ref{tab:algae} and~\ref{tab:dmel}). In \species{D.~melanogaster}, the
sparse implementation of the estimator further reduced the runtime from 58 to 38\,min, and align-ahead reduced
it from 39.5 to 31.0\,min (mean of three paired experiments). Merging batches shortened the loop by another 38\,\% (see Figure~\ref{fig:dmel}b). With merged batches, reads were sampled from 97 to 129 runs instead of 243 to 448 runs (see Table~\ref{tab:merge}). The parallel scan decreased the time for counting a merged batch from
5.9--6.8\,s to 2.0--3.5\,s. However, this only led to a small reduction of the total sampling time (from
18.1--20.4\,min to 16.5--19.4\,min) because the loop then spent more time waiting for downloads (see
Table~\ref{tab:merge}).

\subsection{Effect of smoothing on the selection of runs}
\label{sec:smoothing}

\begin{figure}[t]
  \centering
  \includegraphics[width=\textwidth]{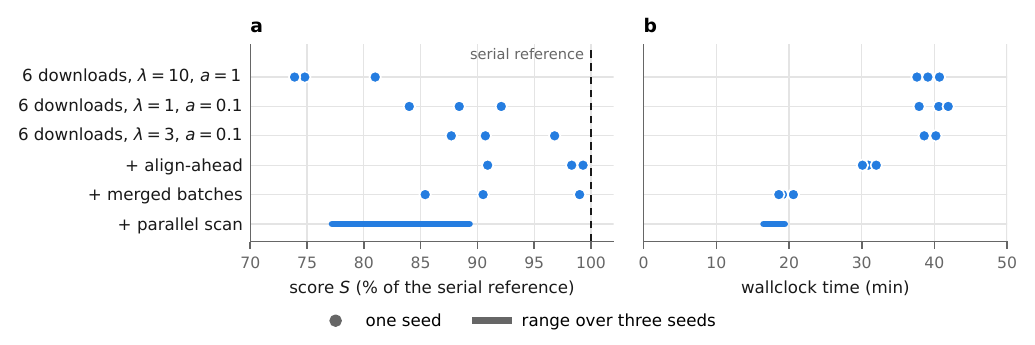}
  \caption{Effect of the development steps in \species{D.~melanogaster}. (a)~Score relative to the serial
    reference. (b)~Wallclock time (the serial reference required 260\,min). Steps marked with + were added to the configuration in the
    row above.}
  \label{fig:dmel}
\end{figure}

In the two algal genomes, pyVARUS reached scores that are close to the serial reference (100.4\,\% in
\species{C.~tenuitheca} and 99.5 to 99.8\,\% in \species{C.~sorokiniana}). In \species{D.~melanogaster}, the scores were lower. With six parallel downloads and the original parameters
$\lambda=10$ and $a=1$, pyVARUS reached only 74 to 81\,\% of the serial reference (three random seeds, see Figure~\ref{fig:dmel}a).

This difference is possibly explained by the runs that were discovered during sampling. The list of candidate runs contains a small
number of runs whose reads are distributed across many more tiles than the reads of other runs. The serial
reference discovered one of them (SRR21970089) with batch 657, and subsequently drew 244 of the remaining 343
batches from it. With $\lambda=10$, the estimated distribution of a run from which a single batch was sampled
is still determined to 90\,\% by the pooled profile. Therefore, the algorithm is not able to distinguish such an
exceptional run from an average run after the first batch. We confirmed this in an offline experiment with 28
selected runs, in which we used the first batch of a run to predict the gain of its second batch. The rank
correlation between predicted and true gain was 0.11 with $\lambda=10$ and $a=1$, and 0.75 with $\lambda=3$
and $a=0.1$ (see Table~\ref{tab:offline}).

This improvement was also observed during sampling. With $\lambda=3$ and $a=0.1$, the mean score in
\species{D.~melanogaster} increased from 77 to 92\,\% of the serial reference, while the runtime remained the
same. Reducing $\lambda$ further to 1 was not beneficial: on average, reads were sampled from 658 instead of
329 runs, 145 instead of 88 batches were rejected, and the mean score was 88\,\% (see Tables~\ref{tab:dmel}
and~\ref{tab:smoothing}). In the algae, the scores with $\lambda=3$ (100.4\,\% in \species{C.~tenuitheca},
99.5 to 99.8\,\% in \species{C.~sorokiniana}) were marginally higher than with $\lambda=10$ (99.7 to 99.9\,\%
and 98.6 to 98.8\,\%, respectively; see Table~\ref{tab:lambda}). We therefore decided to use $\lambda=3$ and
$a=0.1$ as default values in pyVARUS.

However, most of these exceptional runs are not RNA-Seq libraries. According to the metadata in the SRA,
SRR21970089 is the input sample of a ChIP-Seq experiment. Of the nine runs from which most batches were
sampled in the experiments in Table~\ref{tab:smoothing}, seven originate from ChIP-Seq, CUT\&RUN, ATAC-seq,
STARR-seq, or DRIP-seq experiments, one is a PacBio Iso-Seq run, and one is an Illumina RNA-Seq run (see
Table~\ref{tab:libraries}). These runs are part of the list of candidate runs because their library source is
stated as transcriptomic. Their reads represent fragments of the genome and are therefore not restricted to
expressed genes. Since the score counts all uniquely mapped reads (Equation~\ref{eq:score}), such a run yields
a large gain. In \species{D.~melanogaster}, a higher score thus does not imply that more transcript evidence
was sampled, and the increase of the score with $\lambda=3$ partly reflects that the algorithm returns to such
runs sooner. We did not inspect the runs that were sampled in the other genomes.

It should be noted that the score in \species{D.~melanogaster} still depends on the random seed. It ranged
from 77 to 99\,\% of the serial reference across all configurations with $\lambda=3$. In contrast, intron
sensitivity was stable. When considering all introns regardless of their read support, the sensitivity was
between 0.949 and 0.957 in all configurations listed in Table~\ref{tab:dmel} (0.935 was reported for
\species{D.~melanogaster} by \citealp{varus_2019}). The specificity of 0.199 to 0.271 was lower than the previously reported 0.359. However, these values are not directly
comparable, because the number of available runs has increased from 30,207 to 115,457 since then, and because we used a more
recent annotation (FlyBase release 6.54 instead of 6.07). Spurious spliced alignments of reads from the libraries described above
may also contribute to the low specificity: the serial reference had the lowest specificity of all configurations in
Table~\ref{tab:dmel}, and with $\lambda=3$ as well as with $\lambda=1$, the random seed with the highest score had the lowest
specificity (see Table~\ref{tab:smoothing}). If introns were required to be supported by at least two reads, the specificity
increased to 0.293--0.413.

The list of candidate runs may also contain many runs that are not suitable for the target genome. In
\species{C.~sorokiniana}, only 17 out of 391 runs are usable. Since at least one batch has to be
sampled from a run before it can be excluded, 402 to 420 of the 1,000 batches were rejected in this species.
Rejected batches count towards the 1,000 batches.

\subsection{Species with very short introns}

In order to test the alignment of very short introns, we simulated reads from a 2\,Mb genome with 1,195
introns of 15 and 16\,bp, i.e., of the same length as in \species{S.~coeruleus}. None of these introns were
found with HISAT2. With rustar-aligner and a minimal intron length of 15\,bp, pyVARUS recovered 1,193 introns,
and reported 36 false positive introns. In a larger simulated genome (80\,Mb, 48,092 introns), 46,482 introns
were recovered, with 134 false positives (see Table~\ref{tab:introns}). These results were obtained with
simulated data, and an evaluation in a real genome is still lacking.

When using rustar-aligner, it is also beneficial to limit the maximal intron length because this reduces the
runtime. With a limit of 20\,kb, aligning 200,000 read pairs to the genome of \species{S.~coeruleus} took 10
to 11\,s instead of 242\,s, and aligning the same number of read pairs to the genome of \species{Paramecium
bursaria} took 28\,s instead of 290\,s. All introns of these two species are at most 100\,bp long, and the
splice junctions up to this length were identical with and without the limit.

\subsection{Features that were not adopted}

We tested whether it is beneficial to download complete runs to the local disk, instead of individual batches.
This accelerated sampling in \species{C.~tenuitheca}, where only nine runs are available. In
\species{C.~sorokiniana}, however, it led to an increased runtime (see Table~\ref{tab:algae}), and 93\,GB of
data were downloaded, of which 18\,GB belonged to runs that were subsequently rejected. In
\species{D.~melanogaster}, downloading complete runs is out of scope on our hardware.

HISAT2 provides the option \opt{dta}, which tailors alignments for transcript assemblers. Since pyVARUS
assembles transcripts with StringTie, we tested this option in \species{T.~rubripes} and \species{B.~taurus}.
It reduced the number of intron hints by 11 to 21\,\% (see Table~\ref{tab:dta}), and we therefore did not
adopt it. We did not determine which share of the hints that are lost with this option is correct.

\section{Discussion}

We demonstrate that sampling is 11 to 17 times faster than with the serial loop of our Python implementation
if the steps of the VARUS algorithm overlap in time. We did not measure the runtime of the original
implementation in C++. On a node with 48 threads, pyVARUS sampled 1,000 batches within 15 to 26\,min, in genomes
between 39\,Mb and 2.7\,Gb, and with lists of nine to two million available runs. The remaining bottleneck is
the download of reads. In \species{D.~melanogaster}, the loop waited for downloads during 7 to 10 of 17 to
19\,min, and in \species{C.~sorokiniana}, 48 threads did not provide an advantage over 16 threads. Since all
of our measurements were performed on a single cluster with a shared internet connection, the runtime may differ at other sites.

The acceleration possibly comes at a price if a large number of runs is available. In
\species{D.~melanogaster}, the score of pyVARUS was lower than the score of the serial reference. However, the
score largely depends on whether one of the few exceptional runs is discovered early during sampling, and we
only have a single serial execution per genome. In addition, sampling with parallel downloads depends on the
order in which downloads are completed: two executions with the same settings and the same random seed reached
87.7 and 96.8\,\% of the serial reference (seed 2 with $\lambda=3$ in Table~\ref{tab:smoothing}, and without
align-ahead in Table~\ref{tab:ahead}). We are therefore not able to determine to what extent this
difference is caused by chance. Further, the serial reference was executed with $\lambda=10$ and $a=1$, and
we did not execute the serial loop with the default values of pyVARUS. Intron sensitivity was hardly affected: it was between 0.949 and 0.957 in
configurations whose scores ranged from 75 to 100\,\% of the serial reference (see Table~\ref{tab:dmel}).

Most of the exceptional runs in \species{D.~melanogaster} originate from ChIP-Seq and similar experiments (see
Table~\ref{tab:libraries}). A lower score than that of the serial reference, which sampled 244 batches from such a run, is therefore not
necessarily a disadvantage for genome annotation. It also follows that the score alone is not a suitable
measure for comparing configurations if the list of candidate runs contains such libraries. In version 2.3.0,
the query for candidate runs does not consider the library strategy. For species with a large number of runs,
we therefore recommend to inspect in the manifest which runs were sampled most often, or to provide a list of
runs that was filtered by library strategy.

Our evaluation has further limitations. The default values of $\lambda$ and $a$ were selected on three of the
four genomes for which we report runtime and score, i.e., these genomes are not independent test cases. The
individual effects of the sparse estimator, align-ahead, merged batches, and the parallel scan were only
measured in \species{D.~melanogaster}, and the effects of three and six parallel downloads and of the sparse
estimator were only measured with one random seed. Three random seeds are not sufficient to distinguish
configurations whose scores overlap, e.g., $\lambda=1$ and $\lambda=3$ in \species{D.~melanogaster}. The number
of threads was only varied in the smallest genome. Sampling of long reads, sampling from local FASTQ files,
and the usage of rustar-aligner are covered by software tests, but we did not benchmark sampling of real sequencing data with these features.

In Equation~\ref{eq:phat}, the weight of the pooled profile is proportional to the number of tiles, whereas
the batch size is constant. The share of the first batch of a run in $\hat{p}^{\,r}$ therefore decreases with
the size of the genome. For a batch with 35,000 UMRs and the default parameters, it is 28\,\% in
\species{D.~melanogaster}, and about 2\,\% in \species{M.~musculus}. We did not examine whether $\lambda$
should depend on the size of the genome.

A comparison to a random selection of runs and an evaluation of gene prediction accuracy with the sampled
reads are beyond the scope of this manuscript.

\section{Conclusions}

pyVARUS is a command line tool for sampling RNA-Seq reads from the SRA in order to annotate genomes. Compared to a serial execution of the same code, it reduces the time for sampling 1,000 batches from more than four hours to less than 30\,min in the three genomes for which we generated a serial reference, and it extends VARUS to long reads, to local FASTQ files, and to species with very short introns.

\section*{Availability}

pyVARUS is freely available at \url{https://github.com/Gaius-Augustus/pyVARUS} under the GPL-3.0-or-later, and
as a container (\texttt{gaiusaugustus/pyvarus}). This manuscript describes version 2.3.0. The benchmarking script is part of the repository.

\section*{Acknowledgements}

We thank Camille Marchet and Rayan Chikhi, whose work on Logan \citep{logan_2024} gave rise to many improvements in pyVARUS. Our
implementation of the Logan integration was not fast enough to be described as a feature in this manuscript.

\section*{Funding}

Funded by the Deutsche Forschungsgemeinschaft (DFG, German Research Foundation) -- project numbers 552910312;
567443876. L.G.\ was funded by grant 552910312 (AI-GUSTUS) to K.J.H., and K.J.H.\ was funded by grant 567443876
(Heisenberg Programme).

\section*{Declaration of generative AI use}

Claude (Anthropic) was used to implement pyVARUS, to write the scripts that generate the figures, and to draft and revise
the text of this manuscript under the direction of the authors. The authors take full responsibility for the content of this manuscript.

\bibliographystyle{plainnat}
\bibliography{references}

\begin{thebibliography}{13}
\providecommand{\natexlab}[1]{#1}
\providecommand{\url}[1]{\texttt{#1}}
\expandafter\ifx\csname urlstyle\endcsname\relax
  \providecommand{\doi}[1]{doi: #1}\else
  \providecommand{\doi}{doi: \begingroup \urlstyle{rm}\Url}\fi

\bibitem[Chikhi et~al.(2024)Chikhi, Lemane, Loll-Krippleber, Montoliu-Nerin,
  Raffestin, Camargo, Miller, Fiamenghi, Agustinho, Majidian, Autric, Hugues,
  Lee, Faure, Curry, {Moura de Sousa}, Rocha, Koslicki, Medvedev, Gupta, Shen,
  Morales-Tapia, Sihuta, Roy, Brown, Edgar, Korobeynikov, Steinegger, Lareau,
  Peterlongo, and Babaian]{logan_2024}
Rayan Chikhi, T{\'e}o Lemane, Rapha{\"e}l Loll-Krippleber, Merc{\`e}
  Montoliu-Nerin, Brice Raffestin, Antonio~Pedro Camargo, Carson~J. Miller,
  Mateus~Bernabe Fiamenghi, Daniel~Paiva Agustinho, Sina Majidian, Greg Autric,
  Maxime Hugues, Junkyoung Lee, Roland Faure, Kristen~D. Curry, Jorge~A. {Moura
  de Sousa}, Eduardo P.~C. Rocha, David Koslicki, Paul Medvedev, Purav Gupta,
  Jessica Shen, Alejandro Morales-Tapia, Kate Sihuta, Peter~J. Roy, Grant~W.
  Brown, Robert~C. Edgar, Anton Korobeynikov, Martin Steinegger, Caleb~A.
  Lareau, Pierre Peterlongo, and Artem Babaian.
\newblock {Logan: Planetary-Scale Genome Assembly Surveys Life's Diversity}.
\newblock \emph{bioRxiv}, 2024.
\newblock \doi{10.1101/2024.07.30.605881}.
\newblock URL \url{https://doi.org/10.1101/2024.07.30.605881}.

\bibitem[Danecek et~al.(2021)Danecek, Bonfield, Liddle, Marshall, Ohan,
  Pollard, Whitwham, Keane, McCarthy, Davies, and Li]{samtools_2021}
Petr Danecek, James~K. Bonfield, Jennifer Liddle, John Marshall, Valeriu Ohan,
  Martin~O. Pollard, Andrew Whitwham, Thomas Keane, Shane~A. McCarthy,
  Robert~M. Davies, and Heng Li.
\newblock {Twelve years of SAMtools and BCFtools}.
\newblock \emph{GigaScience}, 10\penalty0 (2):\penalty0 giab008, 2021.
\newblock \doi{10.1093/gigascience/giab008}.
\newblock URL \url{https://doi.org/10.1093/gigascience/giab008}.

\bibitem[Di~Tommaso et~al.(2017)Di~Tommaso, Chatzou, Floden, Prieto~Barja,
  Palumbo, and Notredame]{nextflow_2017}
Paolo Di~Tommaso, Maria Chatzou, Evan~W. Floden, Pablo Prieto~Barja, Emilio
  Palumbo, and Cedric Notredame.
\newblock {Nextflow enables reproducible computational workflows}.
\newblock \emph{Nature Biotechnology}, 35\penalty0 (4):\penalty0 316--319,
  2017.
\newblock \doi{10.1038/nbt.3820}.
\newblock URL \url{https://doi.org/10.1038/nbt.3820}.

\bibitem[Dobin et~al.(2013)Dobin, Davis, Schlesinger, Drenkow, Zaleski, Jha,
  Batut, Chaisson, and Gingeras]{star_2013}
Alexander Dobin, Carrie~A. Davis, Felix Schlesinger, Jorg Drenkow, Chris
  Zaleski, Sonali Jha, Philippe Batut, Mark Chaisson, and Thomas~R. Gingeras.
\newblock {STAR: ultrafast universal RNA-seq aligner}.
\newblock \emph{Bioinformatics}, 29\penalty0 (1):\penalty0 15--21, 2013.
\newblock \doi{10.1093/bioinformatics/bts635}.
\newblock URL \url{https://doi.org/10.1093/bioinformatics/bts635}.

\bibitem[Ferguson(2026)]{rustar_2026}
James Ferguson.
\newblock {rustar-aligner: a Rust reimplementation of STAR (Spliced Transcripts
  Alignment to a Reference), the RNA-seq aligner}, 2026.
\newblock URL \url{https://github.com/scverse/rustar-aligner}.

\bibitem[Gabriel et~al.(2024)Gabriel, Br{\r{u}}na, Hoff, Ebel, Lomsadze,
  Borodovsky, and Stanke]{braker3_2024}
Lars Gabriel, Tom{\'a}{\v{s}} Br{\r{u}}na, Katharina~J. Hoff, Matthis Ebel,
  Alexandre Lomsadze, Mark Borodovsky, and Mario Stanke.
\newblock {BRAKER3: Fully automated genome annotation using RNA-seq and protein
  evidence with GeneMark-ETP, AUGUSTUS, and TSEBRA}.
\newblock \emph{Genome Research}, 34\penalty0 (5):\penalty0 769--777, 2024.
\newblock \doi{10.1101/gr.278090.123}.
\newblock URL \url{https://doi.org/10.1101/gr.278090.123}.

\bibitem[Katz et~al.(2022)Katz, Shutov, Lapoint, Kimelman, Brister, and
  O'Sullivan]{sra_2022}
Kenneth Katz, Oleg Shutov, Richard Lapoint, Michael Kimelman, J.~Rodney
  Brister, and Christopher O'Sullivan.
\newblock {The Sequence Read Archive: a decade more of explosive growth}.
\newblock \emph{Nucleic Acids Research}, 50\penalty0 (D1):\penalty0 D387--D390,
  2022.
\newblock \doi{10.1093/nar/gkab1053}.
\newblock URL \url{https://doi.org/10.1093/nar/gkab1053}.

\bibitem[Kim et~al.(2019)Kim, Paggi, Park, Bennett, and Salzberg]{hisat2_2019}
Daehwan Kim, Joseph~M. Paggi, Chanhee Park, Christopher Bennett, and Steven~L.
  Salzberg.
\newblock {Graph-based genome alignment and genotyping with HISAT2 and
  HISAT-genotype}.
\newblock \emph{Nature Biotechnology}, 37\penalty0 (8):\penalty0 907--915,
  2019.
\newblock \doi{10.1038/s41587-019-0201-4}.
\newblock URL \url{https://doi.org/10.1038/s41587-019-0201-4}.

\bibitem[Li(2018)]{minimap2_2018}
Heng Li.
\newblock {Minimap2: pairwise alignment for nucleotide sequences}.
\newblock \emph{Bioinformatics}, 34\penalty0 (18):\penalty0 3094--3100, 2018.
\newblock \doi{10.1093/bioinformatics/bty191}.
\newblock URL \url{https://doi.org/10.1093/bioinformatics/bty191}.

\bibitem[Minoux(1978)]{minoux_1978}
Michel Minoux.
\newblock {Accelerated greedy algorithms for maximizing submodular set
  functions}.
\newblock In J.~Stoer, editor, \emph{{Optimization Techniques: Proceedings of
  the 8th IFIP Conference on Optimization Techniques, W{\"u}rzburg, September
  5--9, 1977}}, Lecture Notes in Control and Information Sciences, pages
  234--243. Springer, 1978.
\newblock \doi{10.1007/BFb0006528}.
\newblock URL \url{https://doi.org/10.1007/BFb0006528}.

\bibitem[Shinder et~al.(2026)Shinder, Pertea, Hu, Rudnick, and
  Pertea]{stringtie_2026}
Ida Shinder, Geo Pertea, Richard Hu, Zoe Rudnick, and Mihaela Pertea.
\newblock {StringTie3 improves total RNA-seq assembly by resolving nascent and
  mature transcripts}.
\newblock \emph{Nature Methods}, 23\penalty0 (6):\penalty0 1126--1137, 2026.
\newblock \doi{10.1038/s41592-026-03080-3}.
\newblock URL \url{https://doi.org/10.1038/s41592-026-03080-3}.

\bibitem[Stanke et~al.(2008)Stanke, Diekhans, Baertsch, and
  Haussler]{augustus_hints_2008}
Mario Stanke, Mark Diekhans, Robert Baertsch, and David Haussler.
\newblock {Using native and syntenically mapped cDNA alignments to improve
  \emph{de novo} gene finding}.
\newblock \emph{Bioinformatics}, 24\penalty0 (5):\penalty0 637--644, 2008.
\newblock \doi{10.1093/bioinformatics/btn013}.
\newblock URL \url{https://doi.org/10.1093/bioinformatics/btn013}.

\bibitem[Stanke et~al.(2019)Stanke, Bruhn, Becker, and Hoff]{varus_2019}
Mario Stanke, Willy Bruhn, Felix Becker, and Katharina~J. Hoff.
\newblock {VARUS: sampling complementary RNA reads from the sequence read
  archive}.
\newblock \emph{BMC Bioinformatics}, 20\penalty0 (1):\penalty0 558, 2019.
\newblock \doi{10.1186/s12859-019-3182-x}.
\newblock URL \url{https://doi.org/10.1186/s12859-019-3182-x}.

\end{thebibliography}

\clearpage
\appendix
\renewcommand{\thetable}{S\arabic{table}}
\renewcommand{\theHtable}{S\arabic{table}}
\setcounter{table}{0}
\setlength{\tabcolsep}{4pt}

\section{Detailed benchmark results}

Here, we provide the detailed results of all experiments. Unless stated otherwise, 1,000 batches were sampled, and ranges refer to several random seeds. Wall is the wallclock time.
The configuration labeled as production is an earlier execution of our first Python version with 2 threads. Table~\ref{tab:estimator} lists the duration of the individual steps
of the loop before we implemented the sparse estimator. Merging batches is beneficial because downloading ten times as many reads takes only 1.3 to 3 times as
long (see Table~\ref{tab:batchsize}). The effect of align-ahead is shown for each random seed in Table~\ref{tab:ahead}.

\begin{table}[!ht]
  \centering\footnotesize
  \caption{Early development steps in the two algal genomes (one random seed). $J_5$ is the Jaccard index of introns with support by at least five reads in comparison to the serial
    reference. In configurations labeled as local, complete runs were downloaded to the local disk. The experiment with six downloads was performed one day after the others.}
  \label{tab:algae}
  \begin{tabular}{@{}lrrrrr@{}}
    \toprule
    Configuration & Rejected & Wall (h) & $S/\sref$ (\%) & Tiles $\geq$10 & $J_5$ \\
    \midrule
    \multicolumn{6}{@{}l}{\species{C.~sorokiniana}} \\
    production, 2 threads & 343 & 4.27 & 100.1 & 7583 & 0.795 \\
    serial reference & 371 & 4.46 & 100.0 & 7565 & 1.000 \\
    new bookkeeping, serial & 371 & 4.45 & 100.0 & 7565 & 1.000 \\
    3 downloads & 387 & 1.27 & 99.6 & 7565 & 0.989 \\
    3 downloads, local & 384 & 1.84 & 99.7 & 7565 & 0.989 \\
    3 downloads, local, 2 threads & 381 & 1.91 & 99.8 & 7567 & 0.989 \\
    6 downloads & 407 & 0.87 & 99.1 & 7564 & -- \\
    \addlinespace
    \multicolumn{6}{@{}l}{\species{C.~tenuitheca}} \\
    production, 2 threads & 0 & 8.62 & 100.0 & 15375 & 0.766 \\
    serial reference & 0 & 4.54 & 100.0 & 15368 & 1.000 \\
    new bookkeeping, serial & 0 & 4.49 & 100.0 & 15368 & 1.000 \\
    3 downloads & 0 & 1.60 & 100.0 & 15368 & 0.994 \\
    3 downloads, local & 0 & 0.65 & 100.0 & 15371 & 0.994 \\
    3 downloads, local, 2 threads & 0 & 1.21 & 100.0 & 15371 & 0.993 \\
    \bottomrule
  \end{tabular}
\end{table}

The production configuration and the serial reference only differ in the random selection of reads and in the number of threads. Their Jaccard index for introns with support by at least five reads is
0.77 to 0.80, which indicates the similarity that can be expected from two executions of the same algorithm. The improved bookkeeping is particularly beneficial if few threads are available: in
\species{C.~tenuitheca} with 2 threads, the total time for counting decreased from 1.89\,h (production) to 10\,min, and the total time for alignment from 1.74\,h to 47\,min.

\begin{table}[!ht]
  \centering\footnotesize
  \caption{Development steps in \species{D.~melanogaster}. We report Sn and Sp for all introns, and for introns with support by at least two reads. Configurations labeled as mean are
    averages of three random seeds, all others were executed with one seed.}
  \label{tab:dmel}
  \begin{tabular}{@{}lrrrrll@{}}
    \toprule
    Configuration & Rejected & Wall & $S/\sref$ & Runs & Sn / Sp & Sn / Sp \\
    & & & (\%) & used & (all) & ($\geq$2) \\
    \midrule
    serial reference & 83 & 4.33\,h & 100.0 & 265 & 0.950 / 0.199 & 0.933 / 0.293 \\
    3 downloads & 86 & 1.58\,h & 83.6 & 310 & 0.957 / 0.223 & 0.943 / 0.342 \\
    6 downloads & 76 & 0.97\,h & 86.1 & 233 & 0.951 / 0.245 & 0.934 / 0.378 \\
    6 downloads, sparse estimator & 83 & 37.6\,min & 74.8 & 260 & 0.953 / 0.265 & 0.938 / 0.410 \\
    \addlinespace
    $\lambda=10$, $a=1$, mean & 71 & 39.1\,min & 76.6 & 272 & 0.951 / 0.271 & 0.935 / 0.413 \\
    $\lambda=1$, $a=0.1$, mean & 145 & 40.1\,min & 88.2 & 658 & 0.954 / 0.228 & 0.938 / 0.356 \\
    $\lambda=3$, $a=0.1$, mean & 88 & 39.7\,min & 91.7 & 329 & 0.949 / 0.244 & 0.933 / 0.374 \\
    \bottomrule
  \end{tabular}
\end{table}

\begin{table}[!ht]
  \centering\footnotesize
  \caption{Average duration of the individual steps per batch (in seconds) in \species{D.~melanogaster} with six parallel downloads, before implementation of the sparse estimator. Downloads are executed
    in parallel to all other steps. The sparse estimator reduced the mean duration of the estimation step from 1.42 to 0.10\,s.}
  \label{tab:estimator}
  \begin{tabular}{@{}lrrrrrr@{}}
    \toprule
    Batches & Download & Align & Count & Splice sites & Estimate & Whole batch \\
    \midrule
    first 100 & 8.2 & 1.0 & 0.6 & 0.1 & 0.2 & 2.1 \\
    last 100 & 7.6 & 1.2 & 0.6 & 0.4 & 2.6 & 4.8 \\
    \bottomrule
  \end{tabular}
\end{table}

\begin{table}[!ht]
  \centering\footnotesize
  \caption{Effect of the smoothing parameters in \species{D.~melanogaster} for each random seed. The last two columns show the run from which most batches were sampled (with the number of
    batches), and the batch numbers at which this run was sampled for the first and for the second time.}
  \label{tab:smoothing}
  \begin{tabular}{@{}lrrrrrrllr@{}}
    \toprule
    & Seed & Wall & Rejected & $S/\sref$ & Tiles & Runs & Sn / Sp & Most-used run & 1st, 2nd \\
    & & (min) & & (\%) & $\geq$10 & used & ($\geq$2) & (batches) & \\
    \midrule
    $\lambda=10$, $a=1$ & 1 & 37.6 & 83 & 74.8 & 22622 & 260 & 0.938 / 0.410 & SRR29129684 (14) & 417, 423 \\
     & 2 & 40.7 & 58 & 73.9 & 22043 & 303 & 0.941 / 0.396 & SRR12634507 (12) & 611, 617 \\
     & 3 & 39.1 & 71 & 81.0 & 25730 & 254 & 0.925 / 0.433 & SRR1297296 (48) & 169, 193 \\
    \addlinespace
    $\lambda=1$, $a=0.1$ & 1 & 40.6 & 141 & 92.1 & 27918 & 593 & 0.941 / 0.300 & SRR35544217 (125) & 780, 786 \\
     & 2 & 41.9 & 143 & 88.4 & 27087 & 686 & 0.941 / 0.383 & SRR8645649 (89) & 222, 228 \\
     & 3 & 37.9 & 152 & 84.0 & 26521 & 696 & 0.932 / 0.385 & SRR15347356 (41) & 210, 215 \\
    \addlinespace
    $\lambda=3$, $a=0.1$ & 1 & 40.2 & 81 & 96.8 & 27793 & 285 & 0.931 / 0.317 & SRR29755228 (263) & 513, 518 \\
     & 2 & 40.2 & 86 & 87.7 & 27132 & 381 & 0.944 / 0.364 & SRR29755174 (47) & 754, 760 \\
     & 3 & 38.6 & 96 & 90.7 & 26827 & 321 & 0.923 / 0.441 & SRR15347363 (114) & 455, 460 \\
    \bottomrule
  \end{tabular}
\end{table}

\begin{table}[!ht]
  \centering\footnotesize
  \caption{Library type of the runs of \species{D.~melanogaster} that are named in this manuscript, according to the metadata in the SRA (retrieved in December 2026). The library
    source of all of these runs is stated as transcriptomic. Batches is the number of batches that were sampled from the run in the respective experiment.}
  \label{tab:libraries}
  \begin{tabular}{@{}llrll@{}}
    \toprule
    Run & Experiment & Batches & Library strategy & Sample \\
    \midrule
    SRR21970089 & serial reference & 244 & ChIP-Seq & input sample of a ChIP-Seq experiment \\
    SRR29129684 & $\lambda=10$, $a=1$, seed 1 & 14 & RNA-Seq & RNA-Seq (Illumina) \\
    SRR12634507 & $\lambda=10$, $a=1$, seed 2 & 12 & RNA-Seq & PacBio Iso-Seq \\
    SRR1297296 & $\lambda=10$, $a=1$, seed 3 & 48 & OTHER & STARR-seq \\
    SRR35544217 & $\lambda=1$, $a=0.1$, seed 1 & 125 & OTHER & STARR-seq, genomic library \\
    SRR8645649 & $\lambda=1$, $a=0.1$, seed 2 & 89 & OTHER & input sample of a DRIP-seq experiment \\
    SRR15347356 & $\lambda=1$, $a=0.1$, seed 3 & 41 & ATAC-seq & ATAC-seq \\
    SRR29755228 & $\lambda=3$, $a=0.1$, seed 1 & 263 & ChIP-Seq & ChIP-Seq \\
    SRR29755174 & $\lambda=3$, $a=0.1$, seed 2 & 47 & OTHER & CUT\&RUN \\
    SRR15347363 & $\lambda=3$, $a=0.1$, seed 3 & 114 & ATAC-seq & ATAC-seq \\
    \addlinespace
    SRR21970091 & Table~\ref{tab:batchsize} & -- & ChIP-Seq & ChIP-Seq \\
    SRR36274151 & Table~\ref{tab:batchsize} & -- & OTHER & screen of cis-regulatory elements \\
    SRR1804047 & Table~\ref{tab:batchsize} & -- & RNA-Seq & RNA-Seq (Illumina) \\
    \bottomrule
  \end{tabular}
\end{table}

\begin{table}[!ht]
  \centering\footnotesize
  \caption{Offline evaluation of the smoothing parameters with 28 selected runs of \species{D.~melanogaster}. The gain of a second batch was predicted from the first batch of each run, and compared to the
    true gain of the second batch ($\rho$ is the rank correlation). As background, we used the final coverage of the serial reference, multiplied by 0.05.}
  \label{tab:offline}
  \begin{tabular}{@{}llrrl@{}}
    \toprule
    $\lambda$ & $a$ & Share of batch 1 in $\hat{p}$ & $\rho$ & Runs preferred to an unsampled run \\
    \midrule
    10 & 1 & 10\,\% & 0.11 & 9 of 28 \\
    3 & 1 & 23\,\% & 0.44 & 0 of 28 \\
    1 & 1 & 37\,\% & 0.62 & 0 of 28 \\
    3 & 0.1 & 28\,\% & 0.75 & 2 of 28 \\
    1 & 0.1 & 52\,\% & 0.94 & 3 of 28 \\
    0.3 & 0.1 & 75\,\% & 0.99 & 0 of 28 \\
    \bottomrule
  \end{tabular}
\end{table}

\begin{table}[!ht]
  \centering\footnotesize
  \caption{Duration of download, alignment, and counting (in seconds) for batches of 50,000 and 500,000 spots from three runs of \species{D.~melanogaster} with 48 threads (mean of two
    repetitions).}
  \label{tab:batchsize}
  \begin{tabular}{@{}lrrrrrrr@{}}
    \toprule
    & & & & & \multicolumn{3}{c}{per 50,000 spots} \\
    \cmidrule(l){6-8}
    Run & Spots & Download & Align & Count & Download & Align & Count \\
    \midrule
    SRR21970091 (paired) & 50,000 & 8.4 & 1.37 & 0.58 & 8.4 & 1.37 & 0.58 \\
     & 500,000 & 25.1 & 7.59 & 4.95 & 2.5 & 0.76 & 0.50 \\
    SRR36274151 (single) & 50,000 & 27.1 & 0.93 & 0.44 & 27.1 & 0.93 & 0.44 \\
     & 500,000 & 34.1 & 4.44 & 4.62 & 3.4 & 0.44 & 0.46 \\
    SRR1804047 (paired) & 50,000 & 5.9 & 1.13 & 0.49 & 5.9 & 1.13 & 0.49 \\
     & 500,000 & 14.7 & 7.07 & 5.04 & 1.5 & 0.71 & 0.50 \\
    \bottomrule
  \end{tabular}
\end{table}

\begin{table}[!ht]
  \centering\footnotesize
  \caption{Effect of align-ahead and of the thread budget in \species{D.~melanogaster} ($\lambda=3$). Wait is the time per batch during which the main thread waits for a download or for an alignment. With
    the thread budget, steps that are executed simultaneously share the available threads (see Table~\ref{tab:merge} for the number of rejected batches and the score of this configuration).}
  \label{tab:ahead}
  \begin{tabular}{@{}llrrrrrrrr@{}}
    \toprule
    & & Loop & Wall & \multicolumn{4}{c}{seconds per batch} & Rejected & $S/\sref$ \\
    \cmidrule(lr){5-8}
    Configuration & Seed & (min) & (min) & all & wait & align & count & & (\%) \\
    \midrule
    without align-ahead & 1 & 36.6 & 38.9 & 2.20 & 1.21 & 1.17 & 0.50 & 86 & 96.5 \\
     & 2 & 39.6 & 42.0 & 2.38 & 1.33 & 1.27 & 0.54 & 59 & 96.8 \\
     & 3 & 35.1 & 37.5 & 2.10 & 1.17 & 1.09 & 0.51 & 88 & 91.2 \\
    with align-ahead & 1 & 28.7 & 30.9 & 1.72 & 0.38 & 1.31 & 0.64 & 59 & 99.3 \\
     & 2 & 29.5 & 32.0 & 1.77 & 0.48 & 1.32 & 0.72 & 57 & 98.3 \\
     & 3 & 27.6 & 30.1 & 1.66 & 0.59 & 1.11 & 0.60 & 90 & 90.9 \\
    with thread budget & 1 & 28.4 & 30.9 & -- & 0.41 & 1.27 & 0.62 & & \\
     & 2 & 29.8 & 32.8 & -- & 0.61 & 1.23 & 0.63 & & \\
     & 3 & 27.4 & 30.1 & -- & 0.61 & 1.06 & 0.58 & & \\
    \bottomrule
  \end{tabular}
\end{table}

\begin{table}[!ht]
  \centering\footnotesize
  \caption{Effect of merged batches and of the parallel scan in \species{D.~melanogaster} ($\lambda=3$). Top: results for each random seed, where wall refers to the complete job, and merged
    is the number of downloads that comprise more than one batch. Bottom: ranges for three random seeds, where count is the time for counting one merged batch, and sampling includes the final merging of alignments.}
  \label{tab:merge}
  \begin{tabular}{@{}lrrrrrrrl@{}}
    \toprule
    & Seed & Loop & Wall & Downloads & Runs & Rejected & $S/\sref$ & Sn / Sp \\
    & & (min) & (min) & (merged) & used & & (\%) & ($\geq$5) \\
    \midrule
    not merged & 1 & 28.4 & 30.9 & 1000 (0) & 243 & 56 & 98.0 & 0.898 / 0.400 \\
     & 2 & 29.8 & 32.8 & 1000 (0) & 448 & 77 & 83.7 & 0.912 / 0.531 \\
     & 3 & 27.4 & 30.1 & 1000 (0) & 383 & 81 & 91.7 & 0.872 / 0.586 \\
    merged & 1 & 18.9 & 20.6 & 257 (101) & 129 & 27 & 85.4 & 0.903 / 0.541 \\
     & 2 & 17.3 & 19.1 & 230 (105) & 111 & 23 & 99.0 & 0.891 / 0.515 \\
     & 3 & 16.7 & 18.6 & 212 (104) & 97 & 19 & 90.5 & 0.876 / 0.582 \\
    \bottomrule
  \end{tabular}

  \medskip
  \begin{tabular}{@{}lrrrrrl@{}}
    \toprule
    & Count & Sampling & Waiting & Rejected & $S/\sref$ & Sn / Sp \\
    & (s) & (min) & (min) & & (\%) & ($\geq$5) \\
    \midrule
    merged & 5.9--6.8 & 18.1--20.4 & 3.2--4.2 & 19--27 & 85.4--99.0 & 0.876--0.903 / 0.515--0.582 \\
    merged, parallel scan & 2.0--3.5 & 16.5--19.4 & 6.6--9.8 & 26--45 & 77.2--89.3 & 0.879--0.914 / 0.483--0.581 \\
    \bottomrule
  \end{tabular}
\end{table}

The scores with the parallel scan were lower than without (see Table~\ref{tab:merge}). This is not caused by the parallel scan itself, because it returned identical counts for three real batches. Instead,
the selection of runs depends on the order in which downloads are completed. With two of the three random seeds, batches were sampled from a larger number of runs (205 to 218, compared to 97 to
129 without the parallel scan).

\begin{table}[!ht]
  \centering\footnotesize
  \caption{Results for the algal genomes with the final settings ($\lambda=3$, $a=0.1$) and with the original smoothing parameters ($\lambda=10$, $a=1$). Ranges are given for three random seeds.}
  \label{tab:lambda}
  \begin{tabular}{@{}llrrrrr@{}}
    \toprule
    & & Wall & Rejected & $S/\sref$ & Tiles $\geq$10 & Introns \\
    & & (min) & & (\%) & & (thousand) \\
    \midrule
    \species{C.~tenuitheca} & $\lambda=3$ & 15.8--16.6 & 0 & 100.4 & 15396--15400 & 193.6--193.7 \\
     & $\lambda=10$ & 13.9--14.0 & 0 & 99.7--99.9 & 15351--15364 & 194.0--194.3 \\
    \addlinespace
    \species{C.~sorokiniana} & $\lambda=3$ & 23.1--25.8 & 402--420 & 99.5--99.8 & 7565--7574 & 144.3--146.1 \\
     & $\lambda=10$ & 19.2--20.2 & 403--414 & 98.6--98.8 & 7554--7564 & 143.7--144.4 \\
    \bottomrule
  \end{tabular}
\end{table}

\begin{table}[!ht]
  \centering\footnotesize
  \caption{Effect of the number of threads in \species{C.~sorokiniana} (one random seed).}
  \label{tab:threads}
  \begin{tabular}{@{}rrrrr@{}}
    \toprule
    Threads & Wall (min) & Rejected & $S/\sref$ (\%) & Introns (thousand) \\
    \midrule
    4 & 32.6 & 413 & 99.5 & 145 \\
    8 & 25.7 & 409 & 99.6 & 145 \\
    16 & 24.6 & 407 & 99.7 & 145 \\
    48 & 25.4 & 420 & 99.5 & 144 \\
    \bottomrule
  \end{tabular}
\end{table}

\begin{table}[!ht]
  \centering\footnotesize
  \caption{Results for \species{M.~musculus}. The score $S$ is given relative to the first row.}
  \label{tab:mouse}
  \begin{tabular}{@{}lrrrrrrll@{}}
    \toprule
    & Seed & Sampling & Job & Rejected & $S$ & Introns & Sn / Sp & Sn / Sp \\
    & & (min) & (min) & & (\%) & (thousand) & (all) & ($\geq$5) \\
    \midrule
    $\lambda=3$, $a=0.1$ & 1 & 15.1 & 16.5 & 6 & 100.0 & 367 & 0.831 / 0.467 & 0.744 / 0.762 \\
     & 2 & 19.9 & 21.3 & 12 & 101.6 & 418 & 0.834 / 0.411 & 0.731 / 0.729 \\
     & 3 & 17.0 & 18.4 & 10 & 89.9 & 388 & 0.858 / 0.455 & 0.771 / 0.752 \\
    $\lambda=10$, $a=1$ & 1 & 15.7 & 17.9 & 10 & 85.9 & 361 & 0.832 / 0.475 & 0.746 / 0.755 \\
    \bottomrule
  \end{tabular}
\end{table}

\begin{table}[!ht]
  \centering\footnotesize
  \caption{Effect of the HISAT2 option \opt{dta} on the number of intron hints and on the number of transcripts in the StringTie assembly (48 threads, two random seeds).}
  \label{tab:dta}
  \begin{tabular}{@{}llrrr@{}}
    \toprule
    Species & \opt{dta} & Seed & Intron hints & Transcripts \\
    \midrule
    \species{T.~rubripes} & no & 1 & 405,505 & 52,195 \\
     & no & 2 & 432,111 & 55,181 \\
     & yes & 1 & 358,737 & 50,706 \\
     & yes & 2 & 385,535 & 55,206 \\
    \addlinespace
    \species{B.~taurus} & no & 1 & 379,843 & 69,485 \\
     & no & 2 & 366,791 & 62,630 \\
     & yes & 1 & 301,036 & 56,531 \\
     & yes & 2 & 316,174 & 66,866 \\
    \bottomrule
  \end{tabular}
\end{table}

\begin{table}[!ht]
  \centering\footnotesize
  \caption{Results for species with very short introns. Top: simulated data with 1,195 introns of 15 and 16\,bp in 400 genes (100,000 read pairs), and with 48,092 introns (two libraries with
    500,000 read pairs each, from which eight batches of 50,000 read pairs were sampled). Bottom: runtime for aligning 200,000 real read pairs with 16 threads, with and without limiting the intron length to 20\,kb. Without
    this limit, HISAT2 reported more than 1,100 splice junctions longer than 20\,kb for the \species{S.~coeruleus} reads.}
  \label{tab:introns}
  \begin{tabular}{@{}llrrr@{}}
    \toprule
    Genome & Aligner & True introns, & Other introns, & True introns, \\
    & & hints & hints & assembly \\
    \midrule
    2\,Mb & rustar, shortest intron 15\,bp & 1,193 of 1,195 & 36 & 1,193 \\
    2\,Mb & HISAT2 & 0 of 1,195 & 74 & 0 \\
    80\,Mb & rustar, shortest intron 15\,bp & 46,482 of 48,092 & 134 & 46,117 \\
    \bottomrule
  \end{tabular}

  \medskip
  \begin{tabular}{@{}llrr@{}}
    \toprule
    Genome & Aligner & No limit (s) & 20\,kb (s) \\
    \midrule
    \species{Stentor coeruleus} & rustar & 242 & 10--11 \\
    \species{Stentor coeruleus} & HISAT2 & 8 & 6 \\
    \species{Paramecium bursaria} & rustar & 290 & 28 \\
    \bottomrule
  \end{tabular}
\end{table}

\end{document}